\documentclass[
prl,
superscriptaddress, twocolumn,
amsmath,amssymb,
aps,
raggedbottom,
nobalancelastpage,
]{revtex4-2}

\UseRawInputEncoding 

\usepackage{graphicx}
\usepackage{color}
\usepackage{subfigure}
\usepackage{float}
\usepackage{amsmath}
\usepackage{ulem}
\usepackage{dcolumn}
\usepackage{bm}
\usepackage{hyperref}
\usepackage{CJKutf8}
\usepackage[utf8]{inputenc}
\usepackage{array}

\newcommand{\exprkcso}{\text{K}_2\text{Co}_2(\text{SeO}_3)_3}

\begin{document}
\newcommand{\thistitle}{
Disorder-Induced Magnetization Plateaus in a Triangular Bilayer Quantum Magnet
}

\title{\thistitle}
\author{Tong Chen}
\altaffiliation{These two authors contributed equally to this work.}
\affiliation{Institute for Quantum Matter and Department of Physics and Astronomy, Johns Hopkins University, Baltimore, MD 21218, USA}
\affiliation{Department of Physics and Astronomy, Rice University, Houston, TX 77005, USA}
\affiliation{Rice Laboratory for Emergent Magnetic Materials and Smalley-Curl Institute, Rice University, Houston, TX 77005, USA}

\author{Yi Xu (\begin{CJK*}{UTF8}{gbsn}徐熠\end{CJK*})}
\altaffiliation{These two authors contributed equally to this work.}
\affiliation{Department of Physics and Astronomy, Rice University, Houston, TX 77005, USA}
\affiliation{Department of Physics, Cornell University, Ithaca, NY 14853, USA}

\author{Juraj Hasik}
 \affiliation{Institute for Theoretical Physics and Delta Institute for Theoretical Physics, University of Amsterdam, Science Park 904, 1098 XH Amsterdam, The Netherlands}
 \affiliation{Department of Physics, University of Zurich, Winterthurerstrasse 190, 8057 Zurich, Switzerland}
 
\author{Bin Gao}
\affiliation{Department of Physics and Astronomy, Rice University, Houston, TX 77005, USA}
\affiliation{Rice Laboratory for Emergent Magnetic Materials and Smalley-Curl Institute, Rice University, Houston, TX 77005, USA}

\author{Chien-Lung Huang}
\affiliation{Department of Physics and Center for Quantum Frontiers of Research and Technology (QFort), National Cheng Kung University, 701, Tainan, Taiwan}

\author{Chris Lygouras}
\affiliation{Institute for Quantum Matter and Department of Physics and Astronomy, Johns Hopkins University, Baltimore, MD 21218, USA}

\author{Shengzhi Zhang}
\affiliation{National High Magnetic Field Laboratory, Los Alamos National Laboratory, Los Alamos, NM 87545, USA}
\affiliation{National High Magnetic Field Laboratory, Florida State University, Tallahassee, FL 32310, USA}

\author{Minseong Lee}
\affiliation{National High Magnetic Field Laboratory, Los Alamos National Laboratory, Los Alamos, NM 87545, USA}

\author{Marcelo Jaime}
\affiliation{National High Magnetic Field Laboratory, Los Alamos National Laboratory, Los Alamos, NM 87545, USA}

\author{Wei Tian}
\affiliation{Neutron Scattering Division, Oak Ridge National Laboratory, Oak Ridge, TN 37831, USA}

\author{J. Ross Stewart}
\affiliation{ISIS Neutron and Muon Source, STFC Rutherford Appleton Laboratory, OX11 0QX, Didcot, United Kingdom}

\author{Helen C. Walker}
\affiliation{ISIS Neutron and Muon Source, STFC Rutherford Appleton Laboratory, OX11 0QX, Didcot, United Kingdom}

\author{Pengcheng Dai}
\affiliation{Department of Physics and Astronomy, Rice University, Houston, TX 77005, USA}
\affiliation{Rice Laboratory for Emergent Magnetic Materials and Smalley-Curl Institute, Rice University, Houston, TX 77005, USA}

\author{Andriy H. Nevidomskyy}
\affiliation{Department of Physics and Astronomy, Rice University, Houston, TX 77005, USA}
\affiliation{Rice Center for Quantum Materials and Advanced Materials Institute, Rice University, Houston, TX 77005, USA}
\affiliation{Division of Condensed Matter Physics and Materials Science, Brookhaven National Laboratory, Upton, New York 11973-5000, USA}

\author{Philippe Corboz}
\affiliation{Institute for Theoretical Physics and Delta Institute for Theoretical Physics, University of Amsterdam, Science Park 904, 1098 XH Amsterdam, The Netherlands}

\author{Collin Broholm}
 \email{broholm@jhu.edu}
\affiliation{Institute for Quantum Matter and Department of Physics and Astronomy, Johns Hopkins University, Baltimore, MD 21218, USA}
\affiliation{Department of Materials Science and Engineering, Johns Hopkins University, Baltimore, MD 21218, USA}

\date{\today}

\begin{abstract}
The interplay between frustrated magnetic and electric dipoles in $\rm K_2Co_2(SeO_3)_3$ is examined using magnetization, neutron scattering, and numerical simulation. The material contains face-sharing spin-$\frac{1}{2}$ Co$^{2+}$  dimers on a triangular lattice. The inter-dimer superexchange is mediated by $\rm(SeO_3)^{2-}$ polyanions with an electric dipole moment. Fractional magnetization plateaus are observed near $\frac{1}{3}, \frac{1}{2}, \frac{2}{3}$, and $\frac{5}{6}$ of saturation. While the $\frac{1}{3}$ and $\frac{2}{3}$ plateaus are associated with relieving magnetic frustration, the $\frac{1}{2}$ and $\frac{5}{6}$ plateaus arise from a bimodal distribution of inter-dimer interactions. The heterogeneity is associated with quenched disorder in the triangular lattice of $\rm(SeO_3)^{2-}$ electric dipoles that bisects the dimers. Comparing magnetic excitations in two plateau phases to iPEPS simulations establishes the character of each mode and yields an effective spin Hamiltonian with intra- and inter-dimer interactions placing $\rm K_2Co_2(SeO_3)_3$ in the intermediate coupling regime. 
\end{abstract}

\maketitle

Frustrated interactions are responsible for a plethora of emergent many-body phenomena in quantum magnets.
Unlike the conventional ferro- and antiferro-magnets where the leading interactions favor unique long-range ordered ground states, they result in  manifolds of nearly degenerate states in frustrated magnets. This brings fluctuations, sub-leading interactions, and quenched disorder to the fore, producing states of matter with anomalous spin correlations, unconventional excitations, and novel responses to external stimuli~\cite{Ramirez1994, Lacroix2011, Moessner2006, balents2010spinliquid, Broholm2020}. 
An archetypal example is the triangular lattice antiferromagnet, where frustration is associated with the non-bipartite geometry of the Bravais lattice. For the classical Ising model in particular, the extensive degeneracy of the ground state manifold is apparent in its non-zero entropy $S=0.32308R$ at $T=0$~\cite{wannier1950antiferromagnetism}. 
Quantum fluctuations lift this degeneracy through the order by disorder mechanism~\cite{villain1980orderbydisorder,rastelli1987order,henley1989ordering,chubukov1992order} resulting in quasi-long range $\sqrt{3}\times\!\sqrt{3}$ magnetic order and potentially a supersolid phase in $\rm K_2Co(SeO_3)_2$ (K212)~\cite{zhu2024kcsosupersolid,chen2026kcsosupersolid}.

Here we explore the bi-layer sister-compound $\mathrm{K_2Co_2(SeO_3)_3}$~\cite{zhong2020-k2c2so3-exp,fu2025bktmagplat,li2025k2co2seo33andrb2ni2seo33} (K223) which exhibits several unusual features, of which the most striking is the appearance of unusual magnetization plateaus in an applied magnetic field. In addition to the familiar $m=1/3$ plateau ($m=M/M_\mathrm{sat}$ is the ratio of the magnetization $M$ to the saturated value) associated with the up-up-down (UUD) phase on the triangular lattice~\cite{chubukov1991triangularmagnetfield,yamamoto2014triangularxxzinmagneticfield,starykh2015frustratedmagnets,shirata2012ba3cosb2o9,chen2026kcsosupersolid,zhu2024kcsosupersolid}, the bilayer K223 exhibits additional plateaus at $m=1/2$, $2/3$ and $5/6$. While the $2/3$ plateau is readily explained by the formation of an interlayer spin singlet on one of the sublattices, the remaining two plateaus are very puzzling. We discover that these are the direct consequence of frustration within the underlying lattice structure. The SeO$_3$ polyanions, which mediate super-exchange interactions, form their own (classical) triangular lattice and the quenched disorder of their electric dipoles imprints exchange disorder within the triangular lattice of magnetic moments. We obtain a detailed microscopic exchange model, with disorder, which provides a quantitative explanation of the evolution in an applied field of both the magnetization and the spectral features in our inelastic neutron data. Combining magnetization and neutron scattering with a variational tensor-network technique, infinite projected entangled pair states (iPEPS)~\cite{verstraete2004peps,jordan08,corboz2011,pepstorch}, we obtain a comprehensive understanding of the unique interplay between structural and magnetic frustration in this material that also provide a route to engineering emergent quantum states. 
Together, our study of K223 and a companion study of its Ni analogue~\cite{Thipe2026k2ni2seo33-disorder} highlight the central role of exchange disorder in the magnetism of both bilayers.

\begin{figure}[t]
    \centering
    \includegraphics[width=\linewidth]{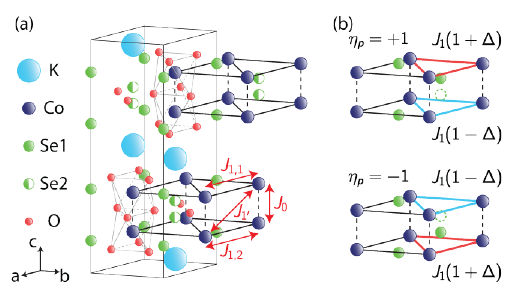}
    \caption{(a) Crystal structure of $\exprkcso$. An effective bilayer model contains interlayer dimer exchange $J_0$ and nearest neighbor intralayer ($J_1$) and interlayer ($J_1'$) exchange interactions.
    (b) The 2 configurations of the disordered $\mathrm{Se}$ atom on a triangular plaquette, which modify exchange interactions between Co spins on the vertices of triangles above and below the poly-anion.}
    \label{fig:crys_struct}
\end{figure}

The structure of K223 is shown in Fig.~\ref{fig:crys_struct}. The chemical and structural similarities with the single layer system K212 where the spin hamiltonian is well known~\cite{zhu2024kcsosupersolid,chen2026kcsosupersolid} informs modeling of K223. In both compounds the Ising spin degrees of freedom come from six-fold oxygen coordinated Co$^{2+}$ with $C_{3v}$ point group symmetry where the $3d^7$ electron configuration forms spin-orbital $J_{\rm eff}=1/2$ Kramers doublets. The polar $(\rm SeO_3)^{2-}$ polyanions mediate anisotropic superexchange interactions. 
In the K212 single layer compound, $\rm SeO_3$ form two layers with oxygen at the vertices of inverted triangles above and below each Co$^{2+}$. Driven by sandwiching K$^{+}$ layers, the ferroelectric polarization of the $(\rm SeO_3)^{2-}$ layers is oriented towards the triangular  Co$^{2+}$ lattice. 
In the double layer compound K223, there are three $(\rm SeO_3)^{2-}$ layers coordinating the Co$^{2+}$ bi-layers, see Fig.~\ref{fig:crys_struct}(a). The top and bottom layers are electrically polarized as in K212. The middle layer, however, coincides with a structural mirror plane wherein the electric dipole moments of $(\rm SeO_3)^{2-}$ with long range dipolar interactions constitute an Ising-like model. The quenched disorder of these electric dipoles modulates the magnetic superexchange coupling between Co$^{2+}$ spins in the two layers as indicated in Fig.~\ref{fig:crys_struct}(b) and explained below. Note that the Co$^{2+}$ layers in K223 are not mirror planes, which admits lower symmetry exchange interactions than for K212.

\begin{figure}[t]
    \centering
    \includegraphics[width=\linewidth]{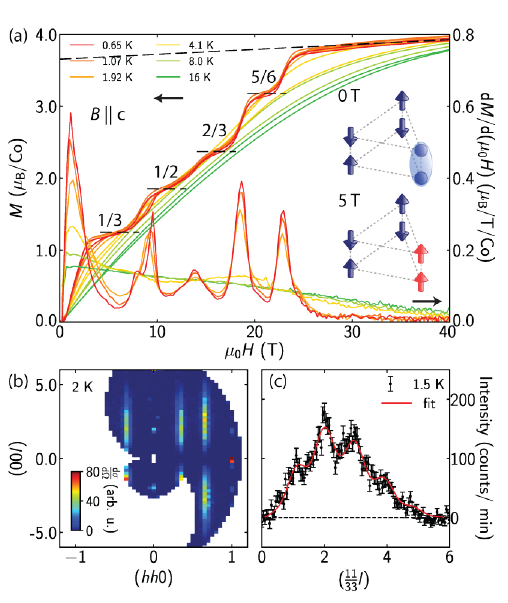}
    \caption{(a) Pulsed-field magnetization as a function of magnetic fields applied along the c-axis during upsweep and downsweep up to $40$~T at various temperatures. Inset shows spin configurations at $0$~T and $5$~T fields determined by elastic magnetic scattering. (b) Elastic neutron scattering intensity map at $T=2$~K and zero field in the $(hh0)$--$(00\ell)$ plane, showing rods of magnetic scattering at $(hh\ell)=(\frac13\frac13\ell)$. (c) $(\frac13\frac13\ell)$ scan at 1.5~K showing modulations along the rods of scattering resulting from strong intra- and weak inter-bilayer correlations. Data at 40~K and 8~K were subtracted as non-magnetic background in panel (b) and (c), respectively.
    }
    \label{fig:exp_results}
\end{figure}

\textit{Triangular bilayer quantum magnets}. We first introduce the key experimental observations for K223. Pulsed-field magnetization measurements, shown at various temperatures in Fig.~\ref{fig:exp_results}(a), reveal a sequence of well-defined plateaus at $1/3$, $1/2$, $2/3$, and $5/6$ of the saturation magnetization, before full polarization is reached at $B\approx 24$~T. Similar plateau structures are known in other spin-dimer systems~\cite{kageyama1999dimersrcubo,kodama2002magneticstrucsrcubo,uchida2001singletgsbamno,uchida2002dimerbamno,nakajima2006singletgsba3cr2o8,singh2007singletgssr3cr2o8}, but the combination of the $1/2$ and near-$5/6$ plateaus is unique to K223 and its Rb analogue among triangular-lattice magnets~\cite{fu2025bktmagplat,xu2026cascadespinliquidsbilayer}.

To identify the model underlying this sequence, we turn to elastic neutron scattering. Although there is no sharp thermal anomaly in specific heat capacity data~\cite{zhong2020-k2c2so3-exp}, low-$T$ magnetic neutron diffraction [Fig.~\ref{fig:exp_results}(b)] shows rods of scattering for wavevector transfer ${\bf Q}=(\frac{1}{3}\frac{1}{3}\ell)$, indicating quasi-2D $\sqrt{3}\times\!\sqrt{3}$ magnetic order with antiferromagnetic intra-dimer correlations. The modulation of the intensity along $(hh\ell)=(\frac13\frac13\ell)$ rods [Fig.~\ref{fig:exp_results}(c)] indicate strong intra-dimer antiferromagnetic correlations and weak correlations between bi-layers. A magnetic structure consistent with the data involves bipartite collinear AFM order with staggered magnetization $2.6(3)~\mu_\mathrm{B}/\mathrm{Co}$, about two thirds of the saturated moment of $3.66(2)~\mu_\mathrm{B}/\mathrm{Co}$, on an emergent honeycomb lattice with 1/3 of the dimers forming singlets~\cite{chen2024emergent-bkt-kk}, as shown by the inset of Fig.~\ref{fig:exp_results}(a).
Elastic neutron scattering experiments further reveal quasi-two-dimensional magnetic correlations consistent with a three-dimer superstructure at $5$~T, corresponding microscopically to a six-site magnetic unit cell of the form UD--DU--UU, shown by the inset of Fig.~\ref{fig:exp_results}(a).

These results establish the bilayer as the minimal magnetic unit. As we show below, however, a uniform bilayer model accounts at the mean-field level only for the 1/3 and 2/3 plateaus and leaves those at 1/2 and 5/6 unexplained. These observations naturally motivate a description beyond uniform disorder-free models. In particular, the intrinsic positional disorder of the $\mathrm{Se}$ atoms suggests a microscopic mechanism for generating spatially varying exchange couplings, which we incorporate in the model below.

\begin{figure*}[t]
    \centering
    \includegraphics[width=0.95\textwidth]{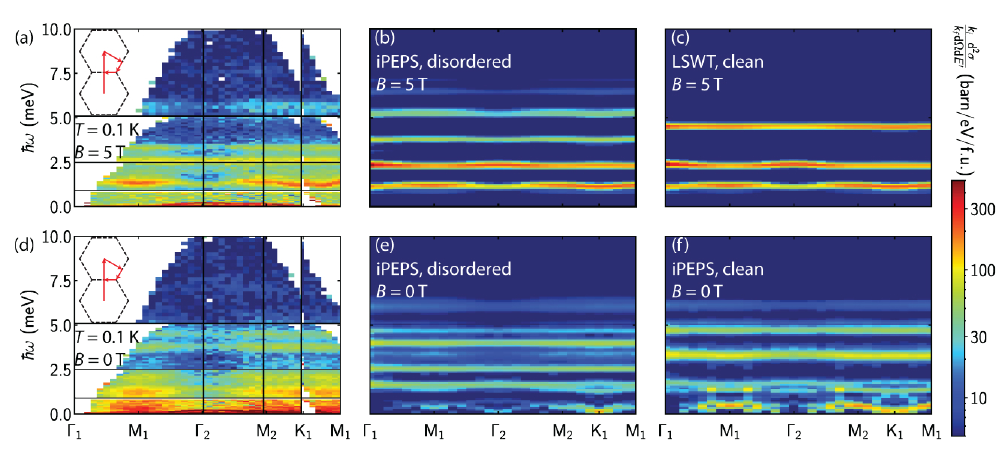}
    \caption{Excitation spectra at $5$~T (top row) and $0$~T (bottom row). (a,d) Experimental inelastic neutron scattering data for $5$~T and $0$~T measured at $T=0.1$~K, respectively. Horizontal black lines delineate data obtained for different $E_i=2.35$~meV, 3.7~meV, 6.68~meV, and 15.52~meV.   (b,e) Disordered iPEPS spectra obtained by combining the $AAA$- and $AAB$-type spectral intensities with weight $1/4$ and $3/4$, respectively. (c) LSWT spectrum of the clean model at $5$~T. (f) iPEPS spectrum of the clean model at $0$~T, where quantum fluctuations are more pronounced. The calculated spectra include the energy-dependent instrumental resolution and an additional phenomenological Gaussian broadening with a full width at half maximum of $0.20$~meV. Averaging over $Q_z$ for the model was matched to the $\hbar\omega$ and $E_i$ dependent ranges of the experimental data.}
    \label{fig:exci_spec}
\end{figure*}

\textit{Disordered bilayer model}. 
The triangular-lattice compound K212~\cite{chen2026kcsosupersolid,zhu2024kcsosupersolid} is a prototypical realization of a quantum Ising magnet exhibiting supersolid behavior under magnetic field, with a well established magnetization plateau at $1/3$. Motivated by this, the bilayer compounds $\mathrm{K_2Co_2(SeO_3)_3}$~\cite{zhong2020-k2c2so3-exp,fu2025bktmagplat} and $\mathrm{Rb_2Co_2(SeO_3)_3}$~\cite{xu2024rbcoseo223,xu2026cascadespinliquidsbilayer} can be naturally viewed as coupled supersolid layers. A minimal description is given by a bilayer triangular-lattice spin-1/2 model,
\begin{align}
    H &= \sum_{i,\alpha} J_{0\alpha} S_{i,1}^\alpha S_{i,2}^\alpha + \sum_{\langle ij\rangle, \ell,\alpha} J_{1\alpha} S_{i,\ell}^\alpha S_{j,\ell}^\alpha \notag\\
    & + \sum_{\langle ij\rangle, \ell\neq\ell',\alpha} J'_{1\alpha} S_{i,\ell}^\alpha S_{j,\ell'}^\alpha -g_z\mu_\mathrm{B} B_z\sum_{i,l}S^z_{i,l},
    \label{Eq:model}
\end{align}
where $\ell^{(\prime)}=1,2$ labels the two layers and $\alpha=x,y,z$, with $J_x=J_y\equiv J_{xy}$ for each bond type. Here $g_z$ is the Land\'e factor for $\rm Co^{2+}$, $\mu_\mathrm{B}$ is the Bohr magneton, $J_0$ is the inter-layer onsite coupling, and $J^{(\prime)}_1$ is the intra(inter)-layer nearest-neighbor exchange coupling, as shown by Fig.~\ref{fig:crys_struct}(a). While the single-layer system supports a $1/3$ plateau, the antiferromagnetic inter-layer coupling $J_0$ stabilizes additional commensurate states in the bilayer system, giving rise in particular to a $2/3$ magnetization plateau associated with dimer-like correlations between the two layers. We consider a representative set of parameters consistent with the experimental regime $J_{0z}=2.2~{\rm meV}, J_{0xy}=0.4~{\rm meV}, J_{1z}=1.85~{\rm meV}, J'_{1z}=0.3~{\rm meV}, J^{(\prime)}_{1xy}/J^{(\prime)}_{1z}=0.1, g=7.32$.

We extend the uniform bilayer model by allowing the intralayer exchange $J_1$ to vary locally in response to $(\rm SeO_3)^{2-}$ displacements. For each triangular plaquette $p$, we assign $\eta_p=+1$ ($-1$) when the Se atom is displaced toward the upper (lower) Co$^{2+}$ layer. Because a single Se atom at the plaquette center affects the exchange pathways in both layers, the same $\eta_p$ controls the $J_1$ modulation in both layers. We take the interlayer couplings $J_0$ and $J'_1$ to be uniform.

In the minimal model, we parametrize this effect as a layer-dependent modulation of the intra-layer nearest neighbor couplings,
\begin{equation}
J^{(p)}_{1,\ell} = J_{1}\bigl[1 - (-1)^{\ell}\eta_p\Delta\bigr],
\label{eq:Delta}
\end{equation}
where $J_{1}$ denotes the average exchange and $\Delta$ measures the strength of the structural disorder. In this parametrization, when the $\mathrm{Se}$ atom is closer to the top layer, the intra-layer exchange in the top (bottom) layer is enhanced (reduced), and vice versa, as shown in Fig.~\ref{fig:crys_struct}(b). We show that the strength of the structural disorder $\Delta=0.4$ is sufficient to quantitatively explain the experimental findings.

The resulting Hamiltonian thus describes a spatial mixture of locally distinct exchange environments. Since the local value of $J_1^{(p)}$ controls the stability of the underlying plateau states, different regions of the system favor either the $1/3$ plateau inherited from the single-layer physics or the $2/3$ plateau stabilized by inter-layer coupling. 

For later reference, we distinguish two local Se environments, denoted $AAA$ and $AAB$, according to whether all three or only two of the three plaquette displacements surrounding a dimer site point toward the same layer. Excluding $AAA$ environments from the disorder ensemble significantly weakens the $1/2$ and $5/6$ plateaus, indicating that $AAA$ environments are essential to the prominence of both plateaus (see End Matter).

\textit{Spin excitations}. We compare the calculated spin excitation spectra with INS measurements at \mbox{$T=0.1$~K} along the momentum path shown in the insets of Fig.~\ref{fig:exci_spec}(a,d). At $5$~T, the INS spectrum exhibits a weakly dispersive branch near $1.3$~meV, a nearly flat mode near $2.6$~meV, and two higher-energy features near $3.4$~meV and $5.5$~meV.
As a reference for the $1/3$ plateau at $5$~T, we calculate the disorder-free spectrum by linear spin-wave theory (LSWT) using \texttt{Sunny.jl} package~\cite{dahlbom2025sunny}. The disorder-free spectrum has three branches, as shown in Fig.~\ref{fig:exci_spec}(c). The highest branch is nearly flat and is predominantly associated with a local spin flip whose energy in the Ising limit is $J_{0z}/2+3J_{1z}-g\mu_\mathrm{B} B_z$. This mode is particularly sensitive to the local modulation of $J_1$.

We then calculate the excitation spectra with the iPEPS excitation ansatz~\cite{adpeps,vanderstraeten15,vanderstraeten19,Ponsioen20-exci_peps}, which has demonstrated its power in terms of simulating spin excitations for triangular lattice quantum magnets~\cite{chi2024dynamicssupersolid,xu2025spindyamicskcso}. At $5$~T, the local spin-flip character of the highest-energy mode motivates an approximation based on the two local Se environments described by Eq.~\eqref{eq:Delta}. We combine the iPEPS spectral intensities of the periodic $AAB$ and $AAA$ configurations with weights $3/4$ and $1/4$, respectively, as expected for independent disorder. Within LSWT, the analogous weighted sum reproduces the main features of the $30\times 30\times2$ disordered-lattice spectrum at $5$~T, including the splitting of the highest clean-model branch. The resulting iPEPS spectrum shown by Fig.~\ref{fig:exci_spec}(b) retains the two lower branches near their disorder-free model energies (Fig.~\ref{fig:exci_spec}(c)) but splits the highest disorder-free branch into several components as detailed in the End Matter. With the disorder amplitude $\Delta=0.4$ set primarily by the magnetization curve, the splitting between the two dominant high-energy components is smaller than measured, while their midpoint is close to the experimental data.

At zero field, the INS spectrum exhibits a series of nearly flat branches spaced by approximately $0.8$~meV, as shown in Fig.~\ref{fig:exci_spec}(d), with the fourth feature near $0.8$~meV weakly resolved. This sequence resembles the nearly equally spaced bands of magnetic scattering reported in K212~\cite{chen2026kcsosupersolid,xu2025spindyamicskcso}.
We again approximate the zero-field disorder average by combining the $AAB$ and $AAA$ iPEPS spectra with the same weights as at $5$~T. The resulting weighted spectrum captures the main features of the INS data [Fig.~\ref{fig:exci_spec}(d--f)]. The two lowest branches correspond to excitations of an interlayer dimer into the $m=0$ and $m=1$ triplet states, respectively. Their energies are set primarily by the interlayer exchange and are largely insensitive to the modulation of $J_1$. 
At higher energies, the weighted spectrum shows a redistribution of spectral weight relative to the clean iPEPS result, with weaker weight in the $2$--$3$~meV range and a prominent nearly dispersionless feature near $4$~meV.

\begin{figure}[t]
    \centering
    \includegraphics[width=0.95\linewidth]{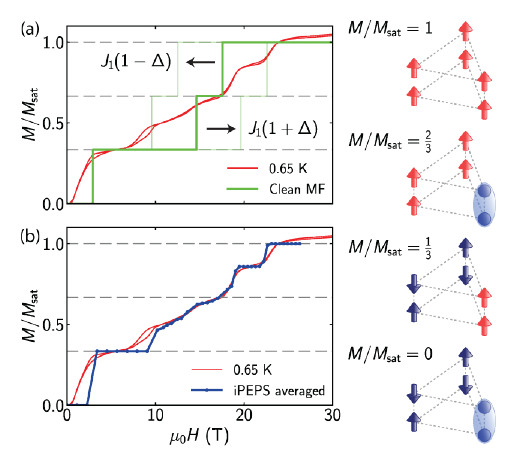}
    \caption{(a) Magnetization curve from mean field (MF) analysis of the disorder-free model in Eq.~\ref{Eq:model} with parameter provided in the text. The lighter curves show uniform bilayers with $J_{1}(1-\Delta)$ or $J_{1}(1+\Delta)$ in both layers. (b) Magnetization curve of $\exprkcso$ from experiment and obtained by $D=5$ iPEPS simulations with a $6\times 6\times2$ unit cell, averaged over 16 random disorder configurations. The error bars indicate the standard error of the disorder average. 
    }
    \label{fig:magnetization_curve}
\end{figure}

\textit{Emergent magnetization plateaus}.---For the clean bilayer, mean-field theory predicts the conventional $1/3$ and $2/3$ magnetization plateaus, with the latter shifting as $J_1$ varies, as shown in Fig.~\ref{fig:magnetization_curve}(a). To investigate how spatial variations in $J_1$ affect this plateau structure, we perform variational simulations using iPEPS. We employ a $6\times6\times2$ unit cell to accommodate the enlarged periodicity induced by magnetic ordering. For each disorder realization, we generate a random binary configuration $\{\eta_p\}$ in Eq.~\eqref{eq:Delta} and compute the corresponding magnetization curve by optimizing the iPEPS tensors. Disorder-averaged observables are obtained by sampling over an ensemble of independent configurations, thereby capturing the effect of spatial inhomogeneity.
As shown in Fig.~\ref{fig:magnetization_curve}(b), our simulations reproduce the characteristic plateau structure observed experimentally, including the conventional $1/3$ and $2/3$ plateaus of the clean system, as well as additional plateaus at $1/2$ and near $5/6$ emerging in the presence of disorder. 
These results demonstrate that the minimal disorder mechanism introduced above provides a quantitative and unified description of the magnetization process in K223 [and also Rb$_2$Co$_2$(SeO$_3$)$_3$].


\textit{Conclusion and discussion}. We have shown that a minimal form of structural disorder provides a unified explanation for the anomalous magnetization plateaus observed in triangular-lattice bilayer compounds K223 (which also applies to $\mathrm{Rb_2Co_2(SeO_3)_3}$). Starting from a bilayer extension of the triangular-lattice quantum Ising magnet, we showed that the two possible orientations of the $\rm SeO_3^{2+}$ polyanion induce a binary modulation of the intralayer exchange, as illustrated in Fig.~\ref{fig:crys_struct}(b). This leads to a spatial mixture of regions that favor distinct plateau states inherited from the  disorder-free system, resulting in emergent plateaus at fractional values $1/2$ and near $5/6$ through an effective averaging mechanism. Structural disorder thus provides an additional route to magnetization plateau formation, complementing mechanisms based on semiclassical UUD order, further-neighbor exchange~\cite{chen2016ising_triangular_further_neighbor}, crystals of dimer triplets~\cite{Tanaka14}, and more exotic crystals of bound triplet pairs as in SrCu$_2$(BO$_3$)$_2$~\cite{corboz14b,vinograd26}.

Using iPEPS simulations with disorder sampling, we reproduce the observed sequence of magnetization plateaus, including both the conventional and disorder-induced plateaus. Furthermore, our analysis of the spin excitation spectrum, combining LSWT and iPEPS excitation ansatz, showed disorder-induced splittings of high-energy modes consistent with our inelastic neutron data. 

Near zero field, the disorder model overestimates the width of the $m=0$ plateau. At $5$~T, the disorder strength chosen to match the magnetization underestimates the splitting of the two dominant high-energy branches. Their midpoint agrees with experiment, supporting the overall exchange scale of the disorder-free model. 
These quantitative discrepancies between our simulations and experiment likely reflect the simplicity of the model, which retains XXZ exchange up to nearest neighbors and treats uncorrelated Se configurations as a source of binary disorder in $J_1$. The same Se environments could also affect the interlayer exchanges $J_0$ and $J_1'$. In particular, each coupling could take distinct values in the $AAA$ and $AAB$ environments, with a binary contrast that can differ from $\Delta$ for $J_1$. These variations could alter the calculated excitation spectrum, as could Dzyaloshinskii--Moriya interactions on $\mathrm{(SeO_3)}^{2-}$-mediated bonds that lack midpoint inversion symmetry.

Overall, our work demonstrates that structural disorder can play an important role in frustrated quantum magnets, not merely as a source of broadening but as a mechanism for \textit{generating} new emergent phenomena. The quenched structural disorder considered here may be extended to other geometries and materials with a bilayer structure, suggesting a general route to engineering novel quantum states through controlled inhomogeneity. It would be particularly interesting to explore the interplay between disorder and quantum fluctuations beyond the present framework, as well as possible connections to glassy dynamics and non-equilibrium behavior in frustrated systems.

\begin{acknowledgments}
\noindent
\textit{Acknowledgements}.---
We gratefully acknowledge valuable discussions with Junyi Zhang and Tsutomu Momoi. Material synthesis at Rice were supported by the U.S. DOE, BES under Grant No. DE-SC0026179. 
Characterization work at JHU and neutron scattering were supported by the U.S. DOE, under Grant No. DE-SC0024469. C.B. was supported by the Gordon and Betty Moore Foundation through the EPIQS program GBMF9456. 
The tensor network calculations by Y.X. and A.H.N. were supported by the U.S. Department of Energy under Basic Energy Sciences Award No. DE-SC0025047. 
Y.X. was supported in part during manuscript preparation by the NSF and Intel Corporation through the AI Research Institutes program under NSF Award No. DMR-2433348.
C.-L.H. was supported by the National Science Technology Council in Taiwan (Grant No. NSTC 115-2112-M-006-005).
This project has received funding from the European Research Council (ERC) under the European Union's Horizon 2020 research and innovation programme (grant agreement No. 101001604) and from the Swiss National Science Foundation through a Consolidator Grant (iTQC, TMCG-2213805).
The computing resources at Rice University were supported in part by the Big-Data Private-Cloud Research Cyberinfrastructure MRI award funded by the U.S. National Science Foundation under Grant No. CNS-1338099 and by Rice University's Center for Research Computing (CRC). 
The research used resources at the High Flux Isotope Reactor, a DOE Office of Science User Facility operated by Oak Ridge National Laboratory. The beam time was allocated to HB-1A (VERITAS) on proposal number IPTS-29705.1. 
Experiments at the ISIS Neutron and Muon Source were supported by beamtime allocations RB2210340 and RB2300014 from the Science and Technology Facilities Council.
A portion of this work was performed at the National High Magnetic Field Laboratory, which is supported by National Science Foundation Cooperative Agreement No. DMR-2128556, the State of Florida, and the U.S. Department of Energy.
We used ChatGPT (OpenAI, GPT-5.6 through GPT 6.3) to polish the manuscript’s language and assist with writing Python scripts for plotting. All theoretical data presented in the figures were computed using iPEPS and LSWT codes written by the authors. The authors take full responsibility for the final text, figures, and scientific conclusions.
\end{acknowledgments}

\UseRawInputEncoding
\renewcommand{\emph}[1]{\textit{#1}}
\bibliography{ref_bl_kcso}



\onecolumngrid 
\begin{center}
    \textbf{End Matter}
\end{center}
\twocolumngrid

\appendix

\textit{Details on the iPEPS calculations}.---An infinite projected entangled-pair state (iPEPS) is a variational tensor network ansatz for representing two-dimensional ground states in the thermodynamic limit~\cite{verstraete2004peps,jordan08}, which has already been applied to a broad range of strongly correlated systems, see e.g. Refs.~\cite{liao17,niesen17b,lee20,hasik22,sinha22, ponsioen23b,nomura23,hasik24,schmoll24,chi2024dynamicssupersolid,xu2025spindyamicskcso,zhang25} and references therein. The ansatz consists of a unit cell of tensors~\cite{corboz2011} that is periodically repeated on a square lattice, here with one tensor per dimer~\cite{Corboz13_shastry}. The accuracy of the ansatz is systematically controlled by the tensor bond dimension $D$. The triangular lattice Hamiltonian is effectively implemented as a square lattice model with an additional next-nearest-neighbor interaction~\cite{Bauer12, corboz2010-nn} along one of the diagonals. The contraction of the 2D tensor network is performed using the corner transfer matrix renormalization group method~\cite{Nishino_1996,orus2009-1} generalized to large unit cells~\cite{corboz2011,corboz14}. To determine the optimal variational parameters for the computation of the magnetization curve for the disordered model, we employ the simple-update imaginary-time evolution algorithm~\cite{jiang2008,corboz2010-nn}. The ground state tensors used for the computation of the spin excitation spectrum are obtained by minimizing the variational energy~\cite{corboz2016ipeps, vanderstraeten16}, using automatic differentiation~\cite{liao19-autodiff,pepstorch}. The excitation spectra are computed based on the iPEPS excitation ansatz~\cite{vanderstraeten15,vanderstraeten19,Ponsioen20-exci_peps,adpeps} up to a bond dimension of $D=3$. 

\begin{figure}[thb]
    \centering
    \includegraphics[width=0.45\linewidth]{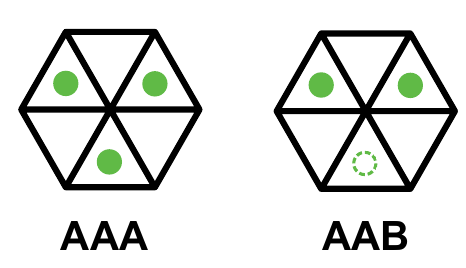}
    \caption{Disorder arrangement around a single site. 
    }
    \label{sup:fig:disorder_config_single_site}
\end{figure}

\textit{Local Disorder Environment at a Single Site}.---Each magnetic site is surrounded by three $(\mathrm{SeO}_3)^{2-}$ plaquettes, and the displacements of their associated Se atoms define two inequivalent types of local disorder environment. In the first, all three neighboring Se atoms are displaced toward the same layer; we refer to this configuration as $AAA$. In the second, two of the three neighbors are displaced toward one layer while the remaining one is displaced toward the opposite layer; we refer to this configuration as $AAB$. The two cases are illustrated in Fig.~\ref{sup:fig:disorder_config_single_site}. Assuming the Se displacement at each plaquette is independent and equally likely to point toward either layer, their probabilities are $p_{AAA}=\frac{1}{4}$ and $p_{AAB}=\frac{3}{4}$: the $AAB$ environment is statistically dominant, while $AAA$ occurs with smaller but non-negligible weight.

As we show below, these local environments capture the dominant effect of the full disordered lattice on both the magnetization process and the excitation spectrum.

\begin{figure}[t]
    \centering
    \includegraphics[width=0.95\linewidth]{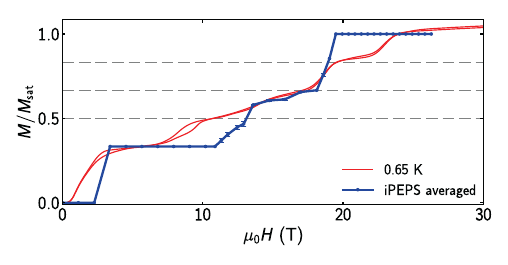}
    \caption{Magnetization curve obtained by $D=5$ iPEPS simulations with a $6\times6\times2$ unit cell, obtained with $16$ random disorder configurations where $AAA$ type local pattern is forbidden. The error bars indicate the standard error of the disorder average.}
    \label{sup:fig:mag_curve_wo_AAA}
\end{figure}

\textit{Magnetization curve with annealed disorder}.---We first examine the role of the $AAA$ environment, despite its lower probability, in the magnetization process by considering annealed disorder. In the main text, the disorder configurations are generated randomly within a $6\times6\times2$ unit cell. As a comparison, we here generate disorder configurations in which all local $AAA$ environments are explicitly forbidden throughout the entire patch.
The resulting magnetization curve obtained from iPEPS is shown in Fig.~\ref{sup:fig:mag_curve_wo_AAA}. Remarkably, the disorder-induced $m=1/2$ and $m=5/6$ plateaus are strongly suppressed once the $AAA$ local environments are removed. This demonstrates that, although the $AAA$ pattern occurs with lower probability, it plays an essential role in stabilizing the additional magnetization plateaus.

\textit{Disorder patterns in the $5$~T excitation spectrum}.---
We next analyze how the $AAB$ and $AAA$ disorder patterns affect the excitation spectrum of the disordered model using linear spin-wave theory (LSWT).
As discussed in the main text, the top branch of the $5$~T spectrum in the UD--DU--UU phase is associated with a local single-spin-flip excitation. In the disorder-free limit its energy is approximately $E_{\text{spin-flip}}=J_{0z}/2+3J_{1z}-g\mu_\mathrm{B} B_z$. By contrast, the two lower branches are controlled primarily by energy scales that do not depend on $J_1$ to leading order. Since the disorder in our model only modulates the intralayer exchange $J_1$, we therefore expect it to primarily affect the top branch, while leaving the lower branches nearly unchanged.

\begin{figure}[b]
    \centering
    \includegraphics[width=0.45\linewidth]{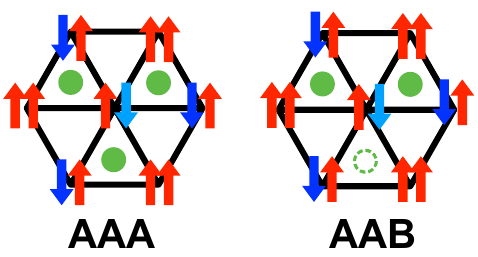}
    \caption{Two different types of disorder configurations for a local spin flip in the UD-DU-UU ($m_z=1/3$) phase. In each panel, the light-blue arrow marks the central down spin that flips.}
    \label{sup:fig:disorder_pattern_for_single_spin_flip}
\end{figure}

Because the spin flip is local, its energy is determined by the immediate disorder environment around the flipped site. The relevant local configurations are precisely the $AAA$ and $AAB$ environments introduced above, as shown in Fig.~\ref{sup:fig:disorder_pattern_for_single_spin_flip}. The modulation of $J_1$ then splits the characteristic energy of the top branch. Within the present convention, the expected shifts are $\Delta E = \pm 3\Delta J_{1z}$ for the $AAA$ environment, and $\Delta E = \pm \Delta J_{1z}$ for the $AAB$ environment. Thus, the binary disorder does not merely broaden the high-energy mode; instead, it generates a discrete multiplet structure associated with the possible local exchange environments.

\begin{figure}[t]
    \centering
    \includegraphics[width=0.9\linewidth]{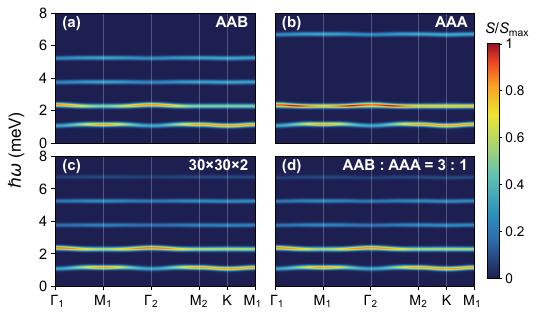}
    \caption{Excitation spectra at $5$~T obtained by LSWT. (a) A $\sqrt{3}\times\sqrt{3}\times2$ unit cell is used with a three-sublattice $AAB$-type disorder pattern. (b) A $\sqrt{3}\times\sqrt{3}\times2$ unit cell is used with a three-sublattice $AAA$-type disorder pattern. (c) A $30\times 30\times2$ supercell with randomly distributed binary disorder is used. (d) The weighted superposition of $AAB$ ($3/4$) spectrum and $AAA$ ($1/4$) spectrum. All panels share a linear scale normalized to the global maximum. 
    }
    \label{sup:fig:spectrum_5T_vs_disorder_pattern}
\end{figure}

To verify this picture, we compute the excitation spectra for the $AAB$ and $AAA$ patterns separately using LSWT with a $\sqrt{3}\times\sqrt{3}\times2$ unit cell. The results are shown in Figs.~\ref{sup:fig:spectrum_5T_vs_disorder_pattern}(a,b), respectively. We then compare these spectra with the result obtained from a $30\times30\times2$ cluster with randomly distributed binary disorder, shown in Fig.~\ref{sup:fig:spectrum_5T_vs_disorder_pattern}(c). Finally, Fig.~\ref{sup:fig:spectrum_5T_vs_disorder_pattern}(d) shows the weighted superposition $\frac{3}{4}S_{AAB}(\mathbf q,\omega)+\frac{1}{4}S_{AAA}(\mathbf q,\omega)$, using the probabilities expected for independent disorder.

The excellent agreement between the large-cluster random-disorder calculation and the weighted $AAB+AAA$ superposition confirms that the dominant features of the disordered spectrum can be understood in terms of the two distinct disorder induced environments. In particular, the four sub-branches of the high-energy mode arise from the two possible local environments and their corresponding positive and negative energy shifts. The stronger intensity of the middle two branches reflects the larger statistical weight of the $AAB$ environment. We note that the color scale is different between Fig.~\ref{fig:exci_spec} and Fig.~\ref{sup:fig:spectrum_5T_vs_disorder_pattern}. 

\end{document}